\documentclass[%
reprint,
superscriptaddress,
amsmath,amssymb,
aps,
]{revtex4-2}

\usepackage{graphicx}
\usepackage{color}
\usepackage{bm}
\newcommand{\add}[1]{\textcolor{blue}{#1}}

\begin{document}

\title{Correlated true randomness and the EPR criterion of reality:\\ Reply to Sienicki and Sienicki}
\author{Roman Schnabel}
\email{roman.schnabel@uni-hamburg.de}
\affiliation{%
Institut f\"ur Quantenphysik und Zentrum f\"ur Optische Quantentechnologien\\
Universit\"at Hamburg, Luruper Chaussee 149, 22761 Hamburg, Germany}

\date{December 28, 2026}

\begin{abstract}
M.~Sienicki and K.~Sienicki [arXiv:2604.13135] have analysed my proposed resolution of the Einstein--Podolsky--Rosen (EPR) paradox in mathematical detail. I agree with their mathematical results, and most of them support my analysis. Their exact treatment of the idealised elastic collision confirms that the original EPR correlations are reached in the limit of strong squeezing. This reply addresses the two points on which I disagree. First, their countermodel to the equivalence of EPR's incompleteness implication and my reformulation uses randomness at the preparation. It therefore does not apply to my reformulation, which concerns randomness arising in the measurement. \add{The equivalence holds for every correct theory, complete or not, because EPR identify ``elements of reality'' with definite values.} Second, they note that deterministic models such as Bohmian mechanics reproduce the quantum statistics without true randomness. In these models, however, the outcome at one location depends on the measurement chosen at the other. In their thought experiment, EPR exclude such an instantaneous action at a distance by their premise that the distant system is not disturbed, so these models cannot rescue the EPR argument. Without action at a distance, Bell tests rule out outcomes fixed in advance. Yet, as I show, EPR's incompleteness implication requires exactly this for perfectly correlated outcomes: it excludes correlated true randomness. \add{In quantum theory, Bell tests that include identical settings refute it directly. Complete quantum theory contains no action at a distance, so their perfectly correlated outcomes must be truly random.} If EPR's premise instead requires the distant system to have a state of its own, complete quantum theory violates it, because this state depends on what is measured on the first. Either way, the EPR argument fails, and the resolution proposed in my manuscript stands.
\end{abstract}

\maketitle

\section{Introduction}
\vspace{-2mm}

In my manuscript \cite{Schnabel2026}, I have argued that the EPR paradox \cite{Einstein1935,Schroedinger1935} is resolved by showing that the implication on which EPR's conclusion rests, called $[\mathrm{I}]$ there, does not hold.
This is the case in particular in the EPR thought experiment: a value that can be predicted with certainty can nevertheless arise truly randomly; it then does not require, and cannot have, a counterpart in the physical theory. Implication $[\mathrm{I}]$ combines EPR's criterion of reality with their condition of completeness and thereby eliminates the notion of reality\add{; Bohr already called EPR's criterion of reality ambiguous} \cite{Bohr1935}. My manuscript rephrases $[\mathrm{I}]$ as $[\mathrm{II}]$: a value that can be predicted with certainty without disturbance does not arise truly randomly. My manuscript further uses the generation of the original EPR entanglement by an elastic collision \cite{Schnabel2025epr} and the alpha decay as examples in which certain prediction and true randomness coexist within quantum theory (QT).

Sienicki and Sienicki \cite{Sienicki2026} have examined my manuscript with a formal analysis. I consider their mathematical results to be correct. Several of them support my analysis directly: perfect conditional prediction is compatible with uniformly random local outcomes (their Theorem~4.1); unconditioned local operations do not signal (Theorem~4.2); a classical source with pre-assigned values does not reproduce the trusted-qubit assemblage of \add{the Bell state} (Proposition~7.3); and their exact Gaussian treatment of the idealised collision confirms the EPR correlations found in Ref.\,\cite{Schnabel2025epr} (Proposition~8.2). I also agree that the uncertainty relation alone does not establish ontological indeterminism (Proposition~8.1) and that exponential memorylessness alone does not exclude predetermined lifetimes (Proposition~9.1).

This reply addresses the two points on which I disagree: the meaning of ``truly random'' (Sec.\,\ref{sec:random}) and the deterministic models together with the criterion of reality (Secs.\,\ref{sec:PIOI} and \ref{sec:det}). \add{Section~\ref{sec:det} also shows that Bell tests which include a pair of settings with perfectly correlated outcomes refute $[\mathrm{I}]$ directly.} It then discusses the elastic collision (Sec.\,\ref{sec:collision}) and the radioactive decay (Sec.\,\ref{sec:decay}). It provides the formal details that complement and support the revised version of Ref.\,\cite{Schnabel2026}.

\vspace{-2mm}
\section{Two meanings of ``truly random''}
\label{sec:random} \vspace{-2mm}

I use the notation of Ref.\,\cite{Sienicki2026}. For a value $v$ of a quantity $q$ in a context $c$, $C$ denotes that $v$ is predicted with certainty, $N$ that the operations in $c$ do not disturb the distant system, $E$ that $v$ is attributed as an element of reality, and $K$ that the theory represents this value. \add{For EPR, the latter means that the wave function contains the value: a complete wave function ``would contain these values; these would then be predictable'' \cite{Einstein1935}. Both $E$ and $K$ refer to the distant system as it is independently of the measurement on the first one, because by $N$ the value must have existed independently of that measurement.} EPR's criterion of reality reads $C \wedge N \Rightarrow E$, and their completeness condition reads $E \Rightarrow K$. \add{Of the four notions of completeness distinguished in Sec.~2 of Ref.\,\cite{Sienicki2026}, I use that of EPR, unless stated otherwise: every element of the physical reality has a counterpart in the theory. A complete theory thus lacks no variable on which an outcome depends.}
Implication $[\mathrm{I}]$, $C \wedge N \wedge \neg K \Rightarrow$ ``$T$ incomplete'', follows from these two, as Sienicki and Sienicki show.

The term ``truly random'' in my reformulation $[\mathrm{II}]$ admits two meanings, which Ref.\,\cite{Sienicki2026} distinguishes in its Remark~7.2:
\begin{itemize}
\item $R_{\rm prep}$: the value was drawn at random at some earlier stage, for instance at the preparation, and then remained fixed;
\item $R_{\rm meas}$: the value does not exist before the measurement and comes into being in the measurement process without a cause.
\end{itemize}
My manuscript and my reformulation use $R_{\rm meas}$. The countermodel of Proposition~7.1 of Ref.\,\cite{Sienicki2026} uses $R_{\rm prep}$: two random signs are drawn at the source and copied to both stations. It correctly shows that $C \wedge N \Rightarrow \neg R_{\rm prep}$ does not follow from EPR's premises. As the authors state themselves, it ``cannot serve as a physical counterexample'' to the measurement-time reading.

For $R_{\rm meas}$, \add{the link between $E$ and $R$ that Ref.\,\cite{Sienicki2026} finds missing (Sec.~7.1) is provided by EPR themselves.} They identify an element of reality with a definite value: ``if both of them had simultaneous reality---and thus definite values---these values would enter into the complete description'' \cite{Einstein1935}. Conversely, \add{they report the usual conclusion in quantum mechanics that a quantity ``has no physical reality'' if its value} ``is thus not predictable, but may be obtained only by a direct measurement'' \cite{Einstein1935}. An element of reality is thus a value that exists before the measurement\add{, or is at least fixed by the state of the system}, and its negation is a value that comes into being in the measurement. \add{That such a value is caused by} the microscopic state of the measuring apparatus is excluded by the correlations themselves: two independent apparatuses at A and B could not yield the perfectly correlated results of the EPR situation, as noted in Ref.\,\cite{Schnabel2026}. \add{That it is caused by the distant measurement is excluded by $N$. It} is therefore truly random in the sense of $R_{\rm meas}$, and
\begin{equation}
E \;\Leftrightarrow\; \neg R_{\rm meas} \, .
\label{eq:bridge}
\end{equation}
\add{The countermodel of Ref.\,\cite{Sienicki2026} fulfils this relation: its values are fixed at the source, so that $E$ holds and $R_{\rm meas}$ does not.}

\textit{Lemma.} \add{In a correct theory, EPR's criterion of reality, $C \wedge N \Rightarrow E$, implication $[\mathrm{I}]$ and my reformulation $[\mathrm{II}]$, $C \wedge N \Rightarrow \neg R_{\rm meas}$, are three forms of the same statement and have the same counterexamples. The completeness of the theory is not presupposed.}

\textit{Proof.} \add{In $[\mathrm{I}]$, EPR infer incompleteness from the predicted value: it is an element of reality that is missing in the theory, $E \wedge \neg K$. Implication $[\mathrm{I}]$ thus states that $C \wedge N \wedge \neg K \Rightarrow E$. If, on the other hand, the theory contains the value, its correctness gives $K \Rightarrow E$: if a correct description of a system contains the value $v$, the system has this value. EPR state this step themselves: if the wave function is an eigenfunction of the operator, the quantity ``has with certainty the value $a$'', and ``there is an element of physical reality corresponding to'' it \cite{Einstein1935}. This step involves no prediction from a distant measurement. With and without a counterpart, $[\mathrm{I}]$ therefore amounts to $C \wedge N \Rightarrow E$, which is EPR's criterion. Conversely, EPR's criterion contains $[\mathrm{I}]$ as the case $\neg K$. By Eq.\,(\ref{eq:bridge}), $E$ can be replaced by $\neg R_{\rm meas}$, which gives $[\mathrm{II}]$.} $\square$

\add{A single value that is predicted with certainty and without disturbance, but comes into being in the measurement, therefore refutes all three forms at once. It was not an element of reality ($\neg E$), a correct theory has no counterpart of it ($\neg K$), and the theory is not incomplete for this reason, because nothing existed that could be missing.}

\add{The Lemma applies to QT irrespective of whether QT is complete. Completeness enters only in the question whether $C \wedge N \wedge R_{\rm meas}$ actually occurs. For the examples within QT, it is a premise, as in EPR's own proof by contradiction. The Bell tests discussed in Sec.\,\ref{sec:det} do not need it. (Read literally, as in Eq.~(7.3) of Ref.\,\cite{Sienicki2026}, $[\mathrm{I}]$ would also be satisfied by a theory that is incomplete for a different reason. For a complete theory, the two readings coincide.)}

\add{The conditional quantum state, which assigns the value $v$ to B once the outcome at A is given, does not contradict the Lemma. For this description of B, the value exists, and the quantum state contains it. Independently of the measurement at A, the quantum state of B does not contain the value (for the singlet state, for instance, it is maximally mixed), and under the premise of completeness the value does not exist. For both descriptions, QT contains a counterpart exactly if there is something that requires one. A value without a counterpart appears only if the value that exists once the outcome at A is given is attributed to B already independently of the measurement at A. EPR's criterion does exactly this, which is not justified for a value that comes into being in the measurement.}

\add{If one nevertheless accepted the conditional state as the counterpart $K$ in $[\mathrm{I}]$, the condition $\neg K$ would not be met in the EPR experiment, and $[\mathrm{I}]$ would provide no argument for incompleteness either: the $\neg K$ that a counterexample to $[\mathrm{I}]$ requires is the same $\neg K$ on which EPR's conclusion rests. The use of two incompatible quantities does not change this. No quantum state contains both a definite position and a definite momentum of B, but this is a deficiency only if B possesses both values independently of which quantity is measured at A.}

The question is therefore whether $C \wedge N \wedge R_{\rm meas}$ can hold. This depends on the reading of $N$.

\section{Parameter independence, outcome independence and the criterion of reality}
\label{sec:PIOI}\vspace{-2mm}

Let $\lambda$ denote the complete state of the pair in the sense of a given theory, $x, y$ the settings and $a, b$ the outcomes at A and B. Jarrett \cite{Jarrett1984} showed that Bell locality, $p(a,b|x,y,\lambda) = p(a|x,\lambda)\,p(b|y,\lambda)$, is equivalent to the conjunction of parameter independence (PI),
\begin{equation}
p(b|x,y,\lambda) = p(b|y,\lambda) \, ,
\label{eq:PI}
\end{equation}
together with the corresponding condition for A, and outcome independence (OI),
\begin{equation}
p(a,b|x,y,\lambda) = p(a|x,y,\lambda)\,p(b|x,y,\lambda) \, .
\label{eq:OI}
\end{equation}
The terms PI and OI are due to Shimony \cite{Shimony1986}. Jarrett called the two conditions ``locality'' and ``completeness''; Shimony's terms are used here to avoid confusion with EPR's condition of completeness.

EPR's non-disturbance premise $N$, ``no real change can take place in the second system in consequence of anything that may be done to the first system'' \cite{Einstein1935}, admits two readings. In its \emph{causal reading}, nothing done at A acts as a cause at B, which in probabilistic terms is PI. The causal reading is the only one that does not refer to EPR's notion of reality. A second reading, in which B possesses a \emph{real state} of its own, independent of what is done at A, reintroduces this notion and with it the ambiguity that led Ref.\,\cite{Schnabel2026} to set it aside.

If QT is complete, $\lambda$ is the quantum state, and PI coincides with no-signalling, which QT fulfils (Theorem~4.2 of Ref.\,\cite{Sienicki2026}). OI, in contrast, is violated: for the Bell state of Theorem~4.1 of Ref.\,\cite{Sienicki2026}, $p(a,b|j,j) = \tfrac12\delta_{ab}$, whereas $p(a|j)\,p(b|j) = \tfrac14$. If the conditional quantum state of B is regarded as B's real state, $N$ is violated in the second reading, because this state depends on the measurement chosen at A, which is Schr\"odinger's steering \cite{Schroedinger1935}. \add{Sienicki and Sienicki rightly caution that no-signalling alone does not exclude a remote influence (Sec.~4.2 of Ref.\,\cite{Sienicki2026}). Such an influence could act on variables that are missing in the quantum state and average out, as in Bohmian mechanics (Sec.\,\ref{sec:det}), or it could act on a real state of B. The first is excluded if QT is complete; the second is the case just described.}

The following simple observation connects EPR's criterion with OI.

\textit{Proposition \add{1}.} Suppose the outcomes $a$ and $b$ are perfectly correlated, i.e., $p(a,b|x,y,\lambda) = 0$ whenever $b \neq f(a)$ for a bijection $f$. Then OI holds if, and only if, the outcome $b$ is determined by $\lambda$, i.e., $p(b|x,y,\lambda) \in \{0,1\}$.

\textit{Proof.} If OI holds, $p(a|\cdot)\,p(b|\cdot) = 0$ for all $b \neq f(a)$. For any $b$ with $p(b|\cdot) > 0$, it follows that $p(a|\cdot) = 0$ for all $a \neq f^{-1}(b)$. Hence $a$ is determined, and by the perfect correlation so is $b$. Conversely, if $b$ is determined by $\lambda$, then $p(a,b|\cdot) = p(a|\cdot)\,\delta_{b,b_0} = p(a|\cdot)\,p(b|\cdot)$. $\square$

For continuous variables, the same argument applies to the conditional distributions. In the EPR situation, $C$ is given by the perfect correlation, and an element of reality $E$ means, by Eq.\,(\ref{eq:bridge}), a value fixed by the complete state. \add{Proposition~1} therefore shows that EPR's criterion of reality, applied to perfectly correlated outcomes, is equivalent to OI. The direction from OI to predetermined values was shown earlier by Suppes and Zanotti \cite{Suppes1976} and by van Fraassen \cite{vanFraassen1982}. Perfect correlation together with PI, in contrast, does not imply predetermined values, as complete QT shows.

This yields the following picture. The conjunction of EPR's criterion and $N$ in its causal reading is the conjunction of OI and PI, i.e., Bell locality, which, together with measurement independence, is refuted by loophole-free Bell tests \cite{Hensen2015,Shalm2015}. \add{This is not restricted to pairs of settings with perfect correlation: in a maximally entangled state, every setting at B has a setting at A with perfectly correlated outcomes, so that, by $N$, the criterion fixes the outcome at B for every setting.} Complete QT retains PI and gives up OI, i.e., it gives up the criterion of reality. Its correlations then arise from a single random event that manifests itself jointly at both locations, which Gisin calls nonlocal randomness \cite{Gisin2014}. Ref.\,\cite{Schnabel2026} expresses this by regarding the entangled system as one single system: decoupling one subsystem from the entangled state is one and the same process as decoupling the other, and it requires no interaction between the subsystems, whereas Bohmian mechanics requires an instantaneous interaction (Sec.\,\ref{sec:det}). Such a joint event has no causal direction: for spacelike separated measurements, even the time order of the two measurements depends on the reference frame. The EPR argument therefore fails under either reading of $N$. In the reading that refers to a real state of B, it fails because complete QT violates $N$; in the causal reading, it fails because the criterion of reality does not hold.

Bohr already stated that the criterion of reality ``contains an essential ambiguity when it is applied to quantum phenomena'' \cite{Bohr1935}. The analysis above identifies precisely which element of the criterion fails: applied to correlated outcomes, it assumes outcome independence.

\vspace{-2mm}
\section{Deterministic representations}
\label{sec:det} \vspace{-2mm}

Sienicki and Sienicki point out that any finite probability table admits a deterministic representation with a setting-independent seed $U$, provided the responses may depend on both settings, $b = g(x,y,U)$ (their Theorem~6.1), and that Bohmian mechanics reproduces the quantum statistics with definite particle positions \cite{Bohm1952}. I agree, and I agree that the uncertainty relation alone therefore does not establish ontological indeterminism.

Both representations, however, violate PI. In the seed representation, $p(b|x,y,U)$ depends on $x$; with $b = g(y,U)$, the CHSH bound is restored (Sec.~6.1 of Ref.\,\cite{Sienicki2026}). In Bohmian mechanics, the motion of particle B depends on the measurement chosen at A, which requires an instantaneous interaction between the particles. Both representations thus satisfy OI, and hence EPR's criterion, at the expense of $N$ already in its causal reading. They therefore cannot rescue the EPR argument, which requires $N$. Within EPR's own framework, the choice is between giving up the criterion of reality (OI) and giving up $N$, and in either case the argument for incompleteness fails.

\add{To conclude from the uncertainty relation that individual outcomes are ontologically random, one needs an additional premise:} the completeness of QT, which is precisely the premise EPR set out to refute. If QT is complete and each measurement has a single outcome, nothing beyond the quantum state can fix an individual value, and the uncertainty relation implies that at least one of two conjugate quantities yields a truly random outcome. In Ref.\,\cite{Schnabel2026}, completeness is therefore a premise, as in EPR's own proof by contradiction, and the result is that the EPR thought experiment provides no reason for incompleteness, not a general proof of completeness. This premise is not arbitrary, however. Colbeck and Renner showed that, if the measurement settings can be chosen freely, an assumption that excludes action at a distance in any extension of QT, no extension of QT can improve its predictions \cite{Colbeck2011}. Within EPR's own requirement that B is not disturbed, completeness in this predictive sense is thus directly supported by the quantum correlations confirmed in Bell tests.

\add{Bell tests also bear on implication $[\mathrm{I}]$ itself. Unlike the EPR thought experiment, they do not necessarily require perfect correlations. Most of them use the CHSH inequality with settings that maximise the violation. For maximally entangled states, no outcome can then be predicted with certainty: all four correlations have a magnitude of $1/\sqrt{2}$, and for the singlet state the analyser orientations at A and B differ in all four pairs of settings. The premise of $[\mathrm{I}]$ is not met, and the falsity of $[\mathrm{I}]$ follows only indirectly, via other settings with perfect correlation (Sec.\,\ref{sec:PIOI}) or through EPR's own proof by contradiction. The premise is met, however, if the settings include a pair with perfectly correlated outcomes. Such tests refute $[\mathrm{I}]$ directly, as the following bound shows.}

\add{\textit{Proposition 2.} Let $a, b = \pm 1$ and $x, y \in \{0,1\}$, let PI hold, and let the settings be chosen independently of $\lambda$. Let $\alpha_x(\lambda)$ and $\beta_y(\lambda)$ denote the mean outcomes at A and B for given $\lambda$. Then $S = \langle ab \rangle_{00} + \langle ab \rangle_{01} + \langle ab \rangle_{10} - \langle ab \rangle_{11}$ obeys}
\begin{equation}
\add{|S| \leq 4 - 2\,\langle |\alpha_0| \rangle \, ,}
\label{eq:bound}
\end{equation}
\add{and the same holds with $\alpha_1$, $\beta_0$ or $\beta_1$ in place of $\alpha_0$. If one of these four outcomes is fixed by $\lambda$, it follows that $|S| \leq 2$.}

\add{\textit{Proof.} By PI, $\alpha_x$ does not depend on $y$, and $\beta_y$ does not depend on $x$. For every $\lambda$, non-negative probabilities require $\langle ab \rangle_{xy} \leq 1 - |\alpha_x - \beta_y|$ and $-\langle ab \rangle_{xy} \leq 1 - |\alpha_x + \beta_y|$. Hence $S(\lambda) \leq 4 - |\alpha_0 - \beta_0| - |\beta_0 - \alpha_1| - |\alpha_1 + \beta_1| - |\alpha_0 - \beta_1|$. The four differences add up to $(\alpha_0 - \beta_0) + (\beta_0 - \alpha_1) + (\alpha_1 + \beta_1) + (\alpha_0 - \beta_1) = 2\alpha_0$, so that $S(\lambda) \leq 4 - 2|\alpha_0|$ by the triangle inequality. Relabelling $b \rightarrow -b$ gives the same bound for $-S(\lambda)$. Averaging over $\lambda$ yields Eq.\,(\ref{eq:bound}). The other three cases follow in the same way.} $\add{\square}$

\add{The bound is equivalent to the result that, without signalling, no theory can predict an outcome with a probability of more than $3/2 - |S|/4$ on average \cite{Pironio2010}. It does not require any perfect correlation and therefore applies to real experiments.}

\add{An anonymous referee of Ref.\,\cite{Schnabel2026} pointed out the following example to me. Two spin-$\tfrac12$ particles in the singlet state are measured along coplanar axes, at $0^\circ$ and $60^\circ$ at A and at $0^\circ$ and $-60^\circ$ at B. The correlations $-\cos\theta$, with $\theta$ the angle between the two axes, are $-1$, $-\tfrac12$, $-\tfrac12$ and $+\tfrac12$, so that $S = -\tfrac52$. For the pair $(0^\circ, 0^\circ)$, the outcome at A predicts the outcome at B with certainty, and the premise of $[\mathrm{I}]$ is met. EPR's criterion declares the predicted outcome a value that is fixed by $\lambda$. By PI and the free choice of the settings, this value is then also fixed in the runs with the other setting at A; no further premise is needed to combine the different contexts (cf.\ Sec.~7.1 of Ref.\,\cite{Sienicki2026}). Proposition~2 would thus require $|S| \leq 2$. The violation therefore refutes EPR's criterion and, by the Lemma, also $[\mathrm{I}]$ and $[\mathrm{II}]$, for exactly the value that is predicted with certainty. This is the independent argument that Ref.\,\cite{Sienicki2026} demands of anyone who challenges the criterion (Sec.~7.1). It does not presuppose the completeness of QT. It presupposes only that QT is correct, as EPR assumed, that $N$ holds in its causal reading, i.e., PI, and that the settings are chosen freely. In every theory that meets these conditions, the value has no counterpart in at least one quarter of the runs, because Eq.\,(\ref{eq:bound}) requires $\langle |\beta_0| \rangle \leq \tfrac34$. In complete QT, it has none in any run, because $\beta_0 = 0$.}

\add{Experiments with many settings come close to this ideal case. The chained Bell inequality extends the CHSH inequality to $n$ settings on each side and contains only pairs of neighbouring settings, whose outcomes are strongly correlated. If PI holds and the outcomes are fixed in advance, the probabilities of a wrong prediction for these $2n$ pairs add up to at least 1. For $n = 18$, Christensen \emph{et al.} measured a sum of $0.126 \pm 0.001$ with entangled photons \cite{Christensen2015}. On average, the outcome on one side thus predicted that on the other correctly in $1 - 0.126/36 = 99.65\,\%$ of the cases. However, in every theory that respects PI and leaves the settings free, more than $87\,\%$ of the outcomes were not fixed in advance, and an outcome could be predicted correctly in advance with a probability of at most $57\,\%$ \cite{Christensen2015}. Within the fair-sampling assumption, the experiment thus confirms that almost certain prediction does not exclude true randomness.}

\add{Independently of Bell tests,} Ref.\,\cite{Schnabel2026} shows directly, with two examples within QT, why $[\mathrm{I}]$ fails.

\vspace{-2mm}
\section{The elastic collision}
\label{sec:collision} \vspace{-2mm}

Proposition~8.2 of Ref.\,\cite{Sienicki2026} gives, for the instantaneous, perfectly reflecting collision map and pure unchirped Gaussian inputs with position variances $\Delta^2 x_{\rm A}$ and $\Delta^2 x_{\rm B}$, the Reid product \cite{Reid1989}
\begin{equation}
R(\kappa,r) = \frac{(1+\kappa)^2 \sqrt{r}}{\sqrt{[(\kappa-1)^2 r + 4\kappa^2][(\kappa-1)^2 + 4r]}} \, ,
\label{eq:R}
\end{equation}
with $\kappa = m_{\rm B}/m_{\rm A}$ and $r = \Delta^2 x_{\rm A}/\Delta^2 x_{\rm B}$. I have verified Eq.\,(\ref{eq:R}) by direct covariance propagation. For $\kappa \neq 1$, $R < 1$ except at $r = \kappa$, and $R \simeq 4/\sqrt{r}$ for $\kappa = 3$ and $r \gg 1$. This confirms the statement of Ref.\,\cite{Schnabel2025epr} that the original EPR correlations, Eqs.\,(2) and (3) of Ref.\,\cite{Schnabel2026}, are reached in the limit of strong squeezing. \add{For the pure output state, $R$ is also the ratio of the inference error to the uncertainty of B's own quantum state, for position as well as for momentum. The state of B thus contains both quantities only up to its own uncertainties, whereas the outcome at A reduces the uncertainty of either of them by the factor $R$. At any finite squeezing with $R<1$, the prediction is more precise than anything contained in the state of B, and EPR's certain prediction is the limit $R \rightarrow 0$.}

\begin{table}[b]
\caption{Reid product $R$ after the idealised collision of $^{39}$K$^+$ (A) and $^{133}$Cs$^+$ (B), $\kappa = 133/39$, prepared in the ground states (or squeezed-thermal states with mean occupation $\bar n$) of traps with frequencies $\Omega_{\rm A}$ and $\Omega_{\rm B}$. $R<1$ certifies EPR steering. Pre-collision spreading and the finite collision duration are neglected.}
\label{tab:KCs}
\begin{ruledtabular}
\begin{tabular}{cccc}
$\Omega_{\rm B}/\Omega_{\rm A}$ & $r$ & $R$ ($\bar n = 0$) & $R$ ($\bar n = 0.1$) \\
\hline
1 & 3.41 & 1.000 & 1.200 \\
3 & 10.2 & 0.884 & 1.061 \\
10 & 34.1 & 0.609 & 0.731 \\
30 & 102 & \add{0.381} & 0.458 \\
100 & 341 & 0.216 & 0.259 \\
\end{tabular}
\end{ruledtabular}
\end{table}

The equality case has a simple physical meaning in the proposed implementation, in which each ion is prepared in the motional ground state of a harmonic trap of frequency $\Omega_{\rm A}$ or $\Omega_{\rm B}$ before the collision. With $\Delta^2 x_i = \hbar/(2 m_i \Omega_i)$, one finds $r = \kappa\,\Omega_{\rm B}/\Omega_{\rm A}$. The condition $r = \kappa$ is therefore equivalent to $\Omega_{\rm A} = \Omega_{\rm B}$. \emph{For $\kappa \neq 1$, ground states of the same trap frequency remain unentangled; entanglement, and EPR steering, arise if, and only if, the two ions are prepared in traps of different frequency.} This is the condition $m_{\rm A}\Delta^2 x_{\rm A} = m_{\rm B}\Delta^2 x_{\rm B}$ for the absence of kinematic entanglement found earlier \cite{Schulman2004,Schmueser2006,Harshman2008}, expressed in terms of the experimental control parameter. Those works considered Gaussian wave packets of different widths, but not the EPR correlations, Reid's criterion or the limit of perfect correlations.

Table~\ref{tab:KCs} evaluates Eq.\,(\ref{eq:R}) for the potassium--caesium pair proposed in Ref.\,\cite{Schnabel2025epr}. A uniform squeezed-thermal occupation $\bar n$ multiplies $R$ by $2\bar n + 1$ (Sec.~8.5 of Ref.\,\cite{Sienicki2026}). Reid products of 0.5, 0.2 and 0.1 require frequency ratios of about 16, 117 and 475, respectively, for ground-state preparation. For $\Omega_{\rm B}/\Omega_{\rm A} = 10$, steering persists up to $\bar n \approx 0.32$. These numbers inherit all idealisations of the collision map, as emphasised in Sec.~8.6 of Ref.\,\cite{Sienicki2026}. An apparatus-level model, including the finite duration of the Coulomb collision, the trap switching and the detection, is the subject of the experimental design. \add{The idealisations do not affect the resolution of the EPR paradox: as in EPR's own thought experiment, it suffices that QT permits the idealised process.}

Two further remarks are in order. First, for the pure Gaussian output state, EPR steering and entanglement coincide (Eq.~(8.24) of Ref.\,\cite{Sienicki2026}); for mixed states they differ in general, as the observation of one-way steering has shown \cite{Haendchen2012}. Second, the Wigner function of the Gaussian output state is positive. Position and momentum measurements alone therefore admit a local model with pre-assigned values \cite{Bell2004}, consistent with the fact that EPR steering does not imply the violation of a Bell inequality \cite{Haendchen2012}. The collision thus demonstrates the consistency of certain prediction and true randomness within QT. The exclusion of pre-assigned values rests, given $N$, on Bell tests with discrete-variable EPR-type correlations, as discussed in \add{Secs.\,\ref{sec:PIOI} and \ref{sec:det}}.

\vspace{-2mm}
\section{Radioactive decay}
\label{sec:decay}\vspace{-2mm}

Radioactive decay is memoryless: a nucleus that has not yet decayed has the same probability of decaying within the next second, however long it has already existed. It does not age, and its survival probability decreases exponentially in time. Proposition~9.1 of Ref.\,\cite{Sienicki2026} shows that this property alone does not exclude predetermined lifetimes: if each nucleus received a fixed lifetime at its preparation, drawn from an exponential distribution, the decay statistics would be exactly the same. I agree. I also agree that quantum decay is not exactly exponential. Immediately after the preparation of an unstable state, its survival probability decreases quadratically rather than linearly in time, as $1-(\Delta H)^2 t^2/\hbar^2$, so that the decay rate starts at zero; this is the basis of the quantum Zeno effect \cite{Misra1977}. Neither point affects the alpha-decay example of Ref.\,\cite{Schnabel2026}. It does not rest on memorylessness but on QT, whose state specifies a decay rate but no decay time\add{, so that $\neg K$ holds}. Its point is the following. The time at which the thorium nucleus appears is predicted with certainty, and without disturbance, by the detection of the alpha particle. EPR's criterion would make this time an element of reality without a counterpart in QT, and would thus declare QT incomplete already for radioactive decay. Predetermined lifetimes, which Proposition~9.1 admits, would be hidden properties that distinguish nuclei that are identical according to QT. EPR's criterion would demand them, whereas complete QT is compatible with the certain prediction, because the prediction is made only after the decay. Ref.\,\cite{Schnabel2026} also distinguishes this situation from that of Bertlmann's socks \cite{Bell2004}: an ideal volume detector registers the alpha particle at the moment of its appearance, whereas the colours of the socks were fixed long before they are observed. This is precisely the difference between randomness in the measurement and randomness at the preparation (Sec.\,\ref{sec:random}). \add{The ideal detector does not suppress the decay by the quantum Zeno effect: it only has to respond fast compared with the lifetime, not with the extremely short quadratic onset.} Since the criterion refers to a single physical quantity and is applied by EPR to each quantity separately \cite{Einstein1935}, a counterexample involving a single quantity suffices to refute it. The second, incompatible observable is needed only to turn the criterion into a conflict with the uncertainty relation.

\vspace{-2mm}
\section{Conclusion}
\vspace{-2mm}

The exact Gaussian treatment of the elastic collision by Sienicki and Sienicki confirms the original EPR correlations. Their countermodel uses randomness at the preparation and therefore does not apply to my reformulation $[\mathrm{II}]$, which concerns randomness in the measurement. \add{For this randomness, EPR's criterion of reality, $[\mathrm{I}]$ and $[\mathrm{II}]$ are three forms of the same statement in every correct theory, whether it is complete or not, and a counterexample to one of them refutes all three} (Sec.\,\ref{sec:random}). Applied to perfectly correlated outcomes, EPR's criterion of reality is outcome independence and thus excludes correlated true randomness (Sec.\,\ref{sec:PIOI}). Complete QT respects parameter independence and violates outcome independence; deterministic models respect outcome independence and violate parameter independence, and thus EPR's premise $N$ in its causal reading (Sec.\,\ref{sec:det}). In neither case does the EPR argument establish incompleteness. If action at a distance is excluded, the Bell tests directly support completeness in the predictive sense \cite{Colbeck2011}. \add{According to QT, Bell tests that include a pair of settings with perfectly correlated outcomes moreover refute EPR's criterion, and with it $[\mathrm{I}]$, directly and without presupposing completeness (Sec.\,\ref{sec:det}).}

Sienicki and Sienicki conclude that their analysis yields no newly discovered inconsistency in the 1935 argument. Ref.\,\cite{Schnabel2026} locates the error not in EPR's deduction but in the setting up of their premises. For EPR, implication $[\mathrm{I}]$ follows from pure logic; it contains, however, a physical assumption, which $[\mathrm{II}]$ makes explicit: the exclusion of correlated true randomness. This assumption is false. The contradiction derived by EPR shows only that at least one of their premises is false: EPR concluded that the assumption that QT is complete is false, whereas Ref.\,\cite{Schnabel2026} shows that implication $[\mathrm{I}]$ is false. \add{Given $N$, the Bell tests mentioned above decide between these two alternatives: $[\mathrm{I}]$ is false.} Neither objection therefore affects Ref.\,\cite{Schnabel2026}: the countermodel concerns a different kind of randomness, and the deterministic models violate EPR's own premise. The result of Ref.\,\cite{Schnabel2026} thus stands: with QT taken as complete, as in EPR's proof by contradiction, the elastic collision and the alpha decay show that a value predicted with certainty without disturbance can nevertheless arise truly randomly, so that $[\mathrm{II}]$ and, by the Lemma, $[\mathrm{I}]$ are false and the EPR thought experiment provides no reason to regard QT as incomplete. \add{Of the questions listed in Sec.~11 of Ref.\,\cite{Sienicki2026}, this answers the one about EPR's criterion. A proof of unrestricted completeness is not claimed.}

\begin{acknowledgments}
I thank M.~Sienicki and K.~Sienicki for their careful analysis, which has helped to sharpen the argument\add{, and an anonymous referee of Ref.\,\cite{Schnabel2026} for comments that led to a more complete proof of the Lemma and for the singlet example in Sec.\,\ref{sec:det}}.
\end{acknowledgments}

\end{document}